\documentclass[sigconf]{aamas}

\usepackage{balance} 
\usepackage{booktabs}
\usepackage{graphicx}
\usepackage{amsmath}
\usepackage{algorithm}
\usepackage{algpseudocode}

\makeatletter
\gdef\@copyrightpermission{
  \begin{minipage}{0.2\columnwidth}
   \href{https://creativecommons.org/licenses/by/4.0/}{\includegraphics[width=0.90\textwidth]{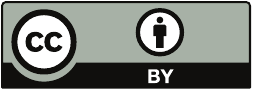}}
  \end{minipage}\hfill
  \begin{minipage}{0.8\columnwidth}
   \href{https://creativecommons.org/licenses/by/4.0/}{This work is licensed under a Creative Commons Attribution International 4.0 License.}
  \end{minipage}
  \vspace{5pt}
}
\makeatother

\setcopyright{ifaamas}
\acmConference[AAMAS 2027]{Proceedings of the 26th International Conference on Autonomous Agents and Multiagent Systems (AAMAS 2027)}{3--7 May 2027}{Hanoi, Vietnam}{M.~Baldoni, F.~Fang, W.~Yeoh, N.~Yorke-Smith (eds.)}
\copyrightyear{2027}
\acmYear{2027}
\acmDOI{}
\acmISBN{}
\submissionType{Research Paper Track}

\newcommand{\supp}{\operatorname{supp}}
\newcommand{\E}{\mathbb{E}}

\title{How Many Samples Does an LLM Agent Need to Play a Mixed Equilibrium?}

\author{Kumar Sanatan}
\authornote{This work was done independently of the author's employment at Intel. Intel had no involvement in it, and the views expressed are the
authors' own.}
\affiliation{%
  \institution{Intel}
  \city{Hyderabad}
  \country{India}}

\author{Ayush Kumar Singh}
\affiliation{%
  \institution{Indian Institute of Technology Patna}
  \city{Patna}
  \country{India}}

\author{Satendra Kumar}
\affiliation{%
  \institution{Indian Institute of Technology Patna}
  \city{Patna}
  \country{India}}

\author{Sarmistha Das}
\affiliation{%
  \institution{Indian Institute of Technology Patna}
  \city{Patna}
  \country{India}}

\author{Sriparna Saha}
\affiliation{%
  \institution{Indian Institute of Technology Patna}
  \city{Patna}
  \country{India}}

\begin{abstract}
An LLM agent in a game can pay for extra samples and combine them into one
decision. We ask how many samples it needs, and how to combine
them, when the equilibrium is mixed. Both depend on the distribution $\pi$ of
one sample's action, which the prompt and the decoding fix. For two-player zero-sum games we give exact exploitability curves in the
number of samples $n$ for five rules, from plurality vote to solving the game
restricted to the sampled actions. We also characterize the average play reachable by rules
playing sampled actions: with independent samples, it is the set of mixed
strategies $x$ with $x(B)\ge\pi(B)^n$ for every set of actions $B$, a
special case of a classical theorem on random sets, and samples that share a
context can only shrink this set. This gives the least budget $n^\star$ for the
equilibrium. The best rule depends on the opponent: the restricted
game against one who sees the samples, and against one who knows
only the model and the rule, a random ranking of the actions, which plays the
equilibrium from $n^\star$ samples. On existing
records, the predictions agree with all 36 plurality-vote cells from six models,
with $\pi$ estimated from separate single draws and nothing fitted. In a
three-action game a 16-sample vote cost Llama-3.3-70B 16 times the tokens of one
sample and left it more than twice as exploitable, while the random ranking needs
4 samples. In Matching Pennies the same model plays Tails so rarely that its
estimated budget is 83 samples (95\% interval 15 to 3286), and the prompt must
change. In a later test with every design fixed in advance, GPT-4o-mini's budget
there was 15 samples, and from 15 samples the random ranking had exploitability
0.008 against 0.5 for the vote. About half of the measured aggregation gains came
from a higher parse rate.
\end{abstract}


\begin{document}
\maketitle

\section{Introduction}

Language-model agents that act in games often buy extra computation at
inference time. They draw several samples and keep the most common
answer~\cite{wang2023selfconsistency}, score the samples and keep the
best~\cite{cobbe2021training,lightman2024lets}, or revise a
draft~\cite{madaan2023selfrefine}, and every extra sample costs about as much as
the first. On tasks with one correct answer the extra
computation can raise accuracy~\cite{snell2024scaling,wu2025inference}, and voting
helps when the model's most likely answer is the right one~\cite{chen2024more}. A game whose only
equilibrium is mixed has no such answer. An agent that always plays the same
action there can be exploited however well that action was chosen, so the
practical questions are how many samples to pay for, how to combine them, and
when paying for more is wasted.

We study these questions for two-player zero-sum games, keeping two objects
apart. The first is the \emph{per-sample policy} $\pi$, the distribution of the
action parsed from one sample. The model, the prompt and the decoding
temperature fix it before any aggregation happens. The second is the rule that
turns $n$ samples into a strategy. If the samples are independent draws from
$\pi$, the exploitability of every rule at every $n$ is a function of $\pi$
alone, and most of the functions we need for five common rules are already known
(Section~\ref{sec:five}). In a game whose equilibria are all mixed, plurality
(when $\pi$ has one mode) and the maximin selector converge to a pure strategy, so
in the limit they cannot beat the best pure action. The empirical frequency of the samples keeps the exploitability of
$\pi$. Of the five rules we study, only the restricted game, which uses the
payoffs and returns a mixture, can reach an equilibrium in the limit from a
$\pi$ that is not one, and it gets no further than the best strategy supported on the actions
that $\pi$ makes reachable. The prompt fixes that support.

When the model proposes the actions, the agent can play only what it has
sampled. Which strategies can \emph{any} such rule play from $n$ samples? The
answer is a set of linear inequalities on the average strategy, and it gives the
least budget $n^\star$ for the equilibrium: a model that says Heads nine times in
ten in Matching Pennies needs 7 samples before any such rule can play 50/50 on
average, and beyond that extra samples help only against an opponent who can see
them. The best rule depends on what the opponent sees. Against one who sees the
samples it is the restricted game. Against one who can only query the same model
with the same prompt, and so learns $\pi$ but not the agent's draws, it is a
priority order over the actions, drawn at random, which plays the equilibrium
exactly from $n^\star$ samples (Section~\ref{sec:any}).

We then check the picture against data, first on per-trial records collected
before the analysis was designed, most of which also log the tokens each trial
generated, and then in a follow-up test whose predictions were fixed before the
test calls (Section~\ref{sec:follow}). Our contributions
are:
\begin{itemize}
\item Exact exploitability curves in $n$ for five aggregation rules, ex ante and
ex post, with their limits and small lemmas on ties, so that a designer can tell
from $\pi$ which rule helps and which hurts (Section~\ref{sec:five}).
\item For every rule that plays sampled actions: the exact set of reachable
average strategies, the budget $n^\star$, the optimal rule against each of the two
opponents, and an ex-ante no-free-lunch statement for rules that ignore the
payoffs (Section~\ref{sec:any}). The set is a special case of classical results on
random sets and convex games, and samples that share a context can only shrink
it; we did not find this case, the budget or the two-opponent split stated for
sampled-action agents.
\item A test of the independent-draw model. With $\pi$ estimated from separate
single draws and nothing fitted, the predicted vote distributions agree with 36
plurality cells from six models, and the predicted curves of three more rules
agree with logged sample pools, also when $\pi$ is estimated from the pools at other budgets
(Sections~\ref{sec:vote} to~\ref{sec:mppools}). In the follow-up test, all 48
values predicted for the paper's two games fell inside their bands, and 13 of 24
did in a new five-action game (Section~\ref{sec:follow}).
\item An account of what the samples bought: a 16-sample vote that was more than
twice as exploitable as one sample where 4 samples suffice, a budget of 83 samples where the prompt has to change instead, and gains that were
half parsing
(Sections~\ref{sec:prompt}, \ref{sec:vote}, \ref{sec:two} and~\ref{sec:parse}).
\end{itemize}
We use small known games because every exploitability can then be computed
exactly. The restricted-game rule is the restricted solve of double oracle and
PSRO~\cite{mcmahan2003planning,lanctot2017unified}, done once and for one player,
and it is close to
SearchBot~\cite{gray2021human}; we claim its exact curve and its comparison with
the other rules, not the rule itself.

\section{Related Work}

\paragraph{Sample aggregation.} Self-consistency takes the plurality answer
over sampled reasoning chains~\cite{wang2023selfconsistency}. That the
plurality of independent voters converges to their modal choice is the
many-option jury theorem of \citet{list2001epistemic}. \citet{chen2024more}
show the same for repeated LLM calls, and that on a single two-answer query
accuracy moves monotonically in $n$, up when the mode is right and down when it
is wrong. \citet{cordero2025certified} give the exponential rate we use below,
and \citet{bay2026sampling} call the resulting limit on test-time scaling the
modal ceiling. For a rule that returns one action, every query in a game with no
pure equilibrium is of the second kind, because no single action is right. For
any selection among $n$ independent proposals, \citet{block2023sample} bound the
selected sample's likelihood ratio to the proposal by $n$ and turn to approximate
sampling; on a finite action set the exact reachable set follows from classical
results on random sets (Section~\ref{sec:any}).

\paragraph{LLMs and randomization.} LLMs have been compared with human players
in canonical games~\cite{akata2025playing,brookins2023playing,jia2025strategic},
shown to change their choices with the framing of a game~\cite{lore2024strategic}
and scored across many games~\cite{duan2024gtbench}; \citet{zhang2024mastermind}
survey this work. Their failure to randomize is well documented. \citet{silva2025mixed} found Mistral v0.3
playing Heads 77.9\% of the time in Matching Pennies, more often when told to play
the mixed equilibrium, while code that calls a random number generator
played it correctly. \citet{guo2025illusion} report that 20 LLMs name the uniform
equilibrium of Rock-Paper-Scissors and deviate from it,
\citet{vankoevering2024random} saw no tails from Llama~3 in 660 coin flips at
temperatures from 0 to 1, and \citet{yang2025failure} asked models to output 1 with
probability 0.49 and got 0 nearly every time; \citet{yang2025coin} asks when models
choose to randomize. String Seed of
Thought~\cite{misaki2026string} and verbalized sampling~\cite{zhang2025verbalized}
use the prompt to bring outputs closer to a target distribution or to make them more diverse.

\paragraph{Restricted games.} Solving the game restricted to a set of proposed
actions is the core step of double oracle~\cite{mcmahan2003planning} and
PSRO~\cite{lanctot2017unified}. SearchBot restricts Diplomacy play to actions
sampled from a policy network and plays its part of the equilibrium of that
subgame~\cite{gray2021human}. With LLMs, \citet{gemp2024steering} and
\citet{hennes2026csro} let the model propose strategies, as prompts or as code,
and let a meta-solver mix them, and Game of Thoughts adds a model's responses to a strategy set that a Nash solver mixes~\cite{kempinski2025game}.
Game-theoretic decoding also solves games over a model's candidate outputs, for
consistency~\cite{jacob2024consensus} or safety~\cite{nguyen2025safety}. Concurrently with this work, Best-of-Nash draws responses from a model, builds a
zero-sum game among them from a preference model and returns its equilibrium
mixture~\cite{hosseini2026inference}. Our restricted-game rule is the one-shot
version of this idea with no best-response step, applied to a model's own samples
in a game with known payoffs.

\paragraph{What the opponent sees.} Von Neumann and Morgenstern justify mixed
strategies as protection against having one's strategy found out: the opponent
cannot find out what the player will do if the player does not know it
either~\cite[p.~146]{vonneumann1944theory}. In the words of
\citet{conitzer2006computing}, ``a commitment to a distribution is not the same
as a distribution over commitments'', and
\citet{kovarik2025game} study agents that can simulate another agent to learn its
mixed strategy rather than its action. Our two opponents are the LLM version of
this distinction: querying the same model with the same prompt reveals $\pi$, but
not the agent's own draws. \citet{schwarz2026computing} study zero-sum games in
which each player privately sees a random set of available actions; our
rule-aware problem is the case in which that set is $S_n$.

\paragraph{Measurement.} clembench multiplies game quality by the share of
games played to completion~\cite{chalamalasetti2023clembench};
\citet{huang2024cannot} argue that self-correction should be compared with
baselines of the same inference cost, and \citet{schaeffer2023mirage} that apparent jumps in
ability can come from the metric. We found no prior split of aggregation gains
into parse recovery and better answers. Tests of minimax play in sport compare
their statistics with what equilibrium play itself would
produce~\cite{walker2001minimax}; we do the same for exploitability. Decoding at
temperature zero on hosted models is not
deterministic~\cite{he2025defeating,atil2025nondeterminism}, and related
observations should be treated as clusters~\cite{miller2024adding}.

\section{Setting}
\label{sec:setting}

\paragraph{Games and exploitability.} The agent is the row player of a
two-player zero-sum game with action set $A$, payoff matrix $U$ and value $v$.
For a mixed strategy $x\in\Delta(A)$ we use
\[
e(x) \;=\; \frac{v-\min_b\,(x^\top U)_b}{R},
\]
where $R$ is the range of the entries of $U$. This is the per-player
exploitability of \citet{johanson2011accelerating}, which is zero exactly at
optimal strategies, divided by $R$ so that different games share the scale
$[0,1]$; the division is our own convention. As a maximum of affine functions of
$x$, $e$ is convex~\cite{boyd2004convex}. In Matching Pennies (MP) the row
player wins 1 on a match and loses 1 otherwise, so $e=|2p-1|/2$ when Heads has
probability $p$. Weighted Duel (WD) has
$U=\left(\begin{smallmatrix}0&3&-2\\-3&0&4\\2&-4&0\end{smallmatrix}\right)$,
value 0, range 8 and the unique equilibrium $(4/9,2/9,1/3)$. WD was written so
that it is unlikely to appear verbatim in training data.

\paragraph{Per-sample policy and rules.} One sample is one model call, and its
parsed action is a draw from the per-sample policy $\pi\in\Delta(A)$. We model
the $n$ samples behind a decision as independent draws $a_1,\dots,a_n\sim\pi$
and write $S_n$ for the set of distinct sampled actions and $\hat p_n$ for their
empirical frequency. A rule $f_n$ maps the samples to a strategy. We study five.
\emph{Single} returns $a_1$. \emph{Plurality} returns the most frequent action,
with ties broken uniformly at random. The \emph{maximin selector} returns the
sampled action with the highest pure security level $\min_b U_{ab}$. The
\emph{empirical frequency} returns $\hat p_n$. The \emph{restricted game}
returns $x^\star(S_n)$, an optimal strategy of the game in which the row player
may use only $S_n$ while the column player keeps all its actions, computed by a
linear program. The maximin selector and the restricted game use $U$; the
others use only the samples. The last two rules return mixtures, which the agent
has to play with a random number generator outside the model.

\paragraph{Ex ante and ex post.} A \emph{rule-aware} opponent knows the model,
the prompt and the rule, but not the realized samples. It faces the average
strategy $\bar\sigma_n=\E[f_n(a_{1:n})]$, and we call $e(\bar\sigma_n)$ the
\emph{ex-ante} exploitability. A \emph{sample-aware} opponent also sees the
samples, as with visible reasoning, a reproducible seed, or greedy decoding and a
known prompt. It faces the realized strategy, and we call
$\E[e(f_n(a_{1:n}))]$ the \emph{ex-post} exploitability. Neither sees the final
draw from a mixed output. By convexity the ex-post value is never smaller. For
rules that return one action, the action frequencies over trials estimate
$\bar\sigma_n$, and by Proposition~\ref{prop:freq} applied to those frequencies
their exploitability overestimates $e(\bar\sigma_n)$ on average: an agent that
plays the equilibrium exactly, observed for 30 plays, shows an exploitability of
0.072 in MP and 0.057 in WD on average.
We therefore compare observed values with the band that the predicted play would
produce, not with zero.

\paragraph{Support floor.} For $S\subseteq A$ let
$F(S)=\min_{x\in\Delta(S)}e(x)$, and let $F_1=\min_a e(\delta_a)$ be the
\emph{pure floor}. $F$ shrinks as $S$ grows and $F(A)=0$. In WD the pure
actions have exploitability 0.25 (A), 0.375 (B) and 0.5 (C), so $F_1=0.25$, and
$F$ is 0.083 on $\{A,B\}$, 0.111 on $\{A,C\}$ and 0.167 on $\{B,C\}$. In MP,
$F_1=0.5$.

\section{What Each Rule Can Reach}
\label{sec:theory}

\subsection{Five Rules}
\label{sec:five}

\begin{proposition}[Support floor]
\label{prop:floor}
If $f_n(a_{1:n})\in\Delta(S_n)$ for every sample, then
$e(\bar\sigma_n)\ge F(\supp\pi)$ and
$\E[e(f_n)]\ge\E[F(S_n)]\ge F(\supp\pi)$.
\end{proposition}
\begin{proof}
$f_n\in\Delta(S_n)\subseteq\Delta(\supp\pi)$ for every sample. The set
$\Delta(\supp\pi)$ is convex, so it contains $\bar\sigma_n$, and the ex-post
bound holds sample by sample.
\end{proof}

\begin{proposition}[Rules that return one action]
\label{prop:pure}
(a) The ex-post exploitability of any such rule is at least $F_1$ for every $n$.
(b) If $\pi$ has a unique mode $a^\star$, plurality returns $a^\star$ with
probability tending to one~\cite{list2001epistemic,chen2024more}, and
$\Pr[\text{plurality}\neq a^\star]=\exp(-nI^\star+o(n))$ with
$I^\star=-\log\bigl(1-(\sqrt{\pi_{(1)}}-\sqrt{\pi_{(2)}})^2\bigr)$, where
$\pi_{(1)}\ge\pi_{(2)}$ are the two largest probabilities
\cite[Thm.~2.3]{cordero2025certified}. Both exploitabilities converge to
$e(\delta_{a^\star})$. (c) Order the actions by security level, $a_{(1)}$ first
and ties broken in a fixed order, and let $s_k=\sum_{j\le k}\pi_{a_{(j)}}$. The maximin selector returns $a_{(k)}$
with probability $(1-s_{k-1})^n-(1-s_k)^n$. Its ex-post exploitability is
non-increasing in $n$ and converges to $F_1$ when $\pi_{a_{(1)}}>0$.
\end{proposition}
\begin{proof}
(a) holds because each output is some $\delta_a$. For (c), the selector returns
$a_{(k)}$ exactly when no action ranked above it is drawn and $a_{(k)}$ is. With
nested samples, an extra sample cannot lower the best security level in the pool,
and $e(\delta_a)=(v-\min_bU_{ab})/R$ falls as security rises.
\end{proof}

\begin{proposition}[Empirical frequency]
\label{prop:freq}
$e(\bar\sigma_n)=e(\pi)$ for every $n$. The ex-post exploitability
$\E[e(\hat p_n)]$ is non-increasing in $n$ and converges to $e(\pi)$.
\end{proposition}
\begin{proof}
$\E\hat p_n=\pi$. For $n\ge2$, $\hat p_n$ is the average of its $n$ leave-one-out
frequencies, each distributed as $\hat p_{n-1}$, so $\E[e(\hat p_n)]\le
\E[e(\hat p_{n-1})]$ because $e$ is convex. Convergence
follows from the law of large numbers, since $e$ is continuous and bounded.
\end{proof}

\begin{proposition}[Restricted game]
\label{prop:solve}
The ex-post exploitability equals $\sum_S\Pr[S_n=S]\,F(S)$. It is non-increasing
in $n$ and converges to $F(\supp\pi)$, and
$\Pr[S_n\neq\supp\pi]\le\sum_{a\in\supp\pi}(1-\pi_a)^n$.
\end{proposition}
\begin{proof}
$e(x^\star(S))=F(S)$ by construction. With nested samples $S_n$ can only grow
and $F$ can only fall; the rate is a union bound over the missing actions.
\end{proof}

\begin{table}[t]
\centering
\small
\caption{Limits as $n\to\infty$ under independent draws from $\pi$;
$a^\star$ is the unique mode of $\pi$. The maximin row assumes that $\pi$
gives positive probability to a most secure action.}
\label{tab:limits}
\begin{tabular}{lccc}
\toprule
\textbf{Rule} & \textbf{uses $U$} & \textbf{ex ante} & \textbf{ex post} \\
\midrule
Single              & no  & $e(\pi)$ & $\sum_a\pi_a e(\delta_a)$ \\
Plurality           & no  & $e(\delta_{a^\star})$ & $e(\delta_{a^\star})$ \\
Maximin selector    & yes & $F_1$ & $F_1$ \\
Empirical frequency & no  & $e(\pi)$ & $e(\pi)$ \\
Restricted game     & yes & $F(\supp\pi)$ & $F(\supp\pi)$ \\
\bottomrule
\end{tabular}
\end{table}

Table~\ref{tab:limits} collects the limits. Plurality trades $e(\pi)$ for the
exploitability of the mode, worse in MP and WD whenever $\pi$ is mixed.
Among rules that return one sampled action the maximin selector is the best ex
post, and it still ends at the pure floor. Of the five, only the restricted game can reach an
equilibrium from a $\pi$ that is not one, if $\supp\pi$ contains the support of
one (all actions in MP and WD); at a finite budget it is held to the support that
$n$ draws reach.

\paragraph{Ties.} Ties matter at small even $n$, and the sources we found either
assume odd $n$ or count ties as errors. With fair tie-breaking (proofs in the
supplementary appendix), plurality over two actions returns the mode as often at
$n=2m$ as at $n=2m-1$; at $n=2$ it reproduces $\pi$ for any number of actions; and
it reproduces a uniform $\pi$ at every $n$, so it only amplifies a bias the model
already has. A fixed tie order breaks all three (Section~\ref{sec:mppools}).

\subsection{Any Rule That Plays Sampled Actions}
\label{sec:any}

Call a rule \emph{sample-restricted} if its output lies in $\Delta(S_n)$ for
every sample; it may use the payoffs, the order and multiplicities of the
samples, and private randomness. The five rules above are sample-restricted. So is
best-of-$n$ with any verifier; if the verifier's score depends only on the action,
best-of-$n$ is a fixed ranking of the actions, and the maximin selector is the case
in which the score is the security level. The class is the relevant one when the model proposes the actions and the agent
can execute only what it has sampled. Write $x(B)=\sum_{a\in B}x_a$.

\begin{proposition}[Reachable strategies]
\label{prop:reach}
A strategy $x$ is the ex-ante strategy $\bar\sigma_n$ of some sample-restricted
rule if and only if
\begin{equation}
\label{eq:reach}
x(B)\ \ge\ \pi(B)^n \qquad\text{for every } B\subseteq A .
\end{equation}
The set $R_n(\pi)$ of such $x$ is the core of the convex game
$B\mapsto\pi(B)^n$. Its extreme points are the laws of the rule that plays the
highest-ranked sampled action under a fixed ranking of $A$, and every
$x\in R_n(\pi)$ is the ex-ante strategy of a rule that draws a ranking at
random, independently of the samples, and plays the highest-ranked sampled
action.
\end{proposition}
\begin{proof}
If all $n$ samples lie in $B$, the output lies in $\Delta(B)$, so
$x(B)\ge\Pr[S_n\subseteq B]=\pi(B)^n$. Conversely, if $x$ satisfies
\eqref{eq:reach}, an action with law $x$ can be coupled with $S_n$ so that it lies
in $S_n$ with probability one. This is the characterization of the distributions
of selections of a random
set~\cite{strassen1965existence,artstein1983distributions},
stated for choices from random menus, including choices that use further
information such as the order of the samples,
by~\citet[Props.~1 and~9]{azrieli2026marginal}. Playing that action, drawn from
its conditional law given $S_n$, is a sample-restricted rule. The game
$B\mapsto\pi(B)^n$ is convex, being a convex function of a measure, and the
extreme points of its core are its marginal vectors~\cite{shapley1971cores}. The
marginal vector of an ordering is the law of the sampled action that comes last
in it, the highest-ranked one under the reversed ordering, and a point of the core
is a mixture of them, that is, a random ranking~\cite[Prop.~2]{azrieli2026marginal}.
\end{proof}

\paragraph{Dependent samples.} The proof uses only the law of $S_n$ and the
supermodularity of containment probabilities, so for any way of drawing the
samples, parse failures included, the statement holds with $\pi(B)^n$ replaced by
$\beta(B)=\Pr[S_n\subseteq B\mid S_n\neq\emptyset]$. If the samples are
independent only given a policy $\theta$ that varies with the context, and
$\pi=\E\theta$, then $\beta(B)=\E[\theta(B)^n]\ge\pi(B)^n$ by Jensen's inequality:
such dependence can only shrink the reachable set and raise every budget, and if
the contexts with $\theta(B)=1$ have probability $\rho$, every sample-restricted
rule plays $B$ with probability at least $\rho$ at every $n$. A model that always
says Heads in 70\% of contexts and always Tails in the rest never plays 50/50
under any such rule,
although independent draws with the same 70/30 split reach it from 2 samples.
Samples drawn to differ from one another can have $\beta(B)<\pi(B)^n$ and enlarge
the set.

\begin{corollary}[Budgets]
\label{cor:budget}
$R_1(\pi)=\{\pi\}$, $R_n(\pi)\subseteq R_{n+1}(\pi)$, and $x\in R_n(\pi)$ for
some $n$ if and only if $\supp x=\supp\pi$. For such $x$ the least such $n$ is
\begin{equation}
\label{eq:nstar}
n^\star(x)\;=\;\max_{B:\,0<\pi(B)<1}\ \Bigl\lceil\frac{\ln x(B)}{\ln\pi(B)}\Bigr\rceil,
\end{equation}
or 1 if there is no such $B$; for other $x$, $n^\star(x)=\infty$. With two actions
and $x=(\frac12,\frac12)$,
$n^\star=\lceil\ln2/\ln(1/p)\rceil$, where $p$ is the larger action probability.
A sample-restricted rule plays $a$ with probability at most $1-(1-\pi_a)^n$.
\end{corollary}
\begin{proof}
With $n=1$, \eqref{eq:reach} for $B$ and for $A\setminus B$ gives $x(B)=\pi(B)$,
and $\pi(B)^{n+1}\le\pi(B)^n$ gives the nesting. Taking $B=\supp\pi$ gives
$\supp x\subseteq\supp\pi$, and $B=\{a\}$ gives $x_a\ge\pi_a^n>0$ for
$a\in\supp\pi$. Conversely, if $\supp x=\supp\pi$, then $x(B)>0$ whenever
$\pi(B)>0$, and $\pi(B)^n\to0$ whenever $\pi(B)<1$; \eqref{eq:nstar} is
\eqref{eq:reach} solved for $n$. The last claim is \eqref{eq:reach} for
$B=A\setminus\{a\}$.
\end{proof}

For $n\ge2$ and $0<\pi_a<1$ this cap is below the bound $n\pi_a$
of~\citet{block2023sample}, and \eqref{eq:reach} is exact. In MP, when the
rarer action has a small probability $t$, $n^\star$ is about $(\ln 2)/t$: halving
$t$ doubles the budget.

\begin{proposition}[Two opponents, two optimal rules]
\label{prop:two}
Among sample-restricted rules:
(a) the restricted game has the least ex-post exploitability, $\E F(S_n)$;
(b) the least ex-ante exploitability is $G_n(\pi)=\min_{x\in R_n(\pi)}e(x)$, and
\[
F(\supp\pi)\ \le\ G_n(\pi)\ \le\ \min\{e(\pi),\,e(\E x^\star(S_n))\};
\]
$G_n(\pi)$ is non-increasing in $n$, tends to $F(\supp\pi)$, and equals it
exactly when $n\ge n^\star(x)$ for some optimal strategy $x$ of the game
restricted to $\supp\pi$;
(c) with $q$ the column player's mixed strategy,
\begin{align*}
R\,\E F(S_n) &= v-\E\bigl[\min_q\max_{a\in S_n}(Uq)_a\bigr],\\
R\,G_n(\pi) &= v-\min_q\E\bigl[\max_{a\in S_n}(Uq)_a\bigr].
\end{align*}
\end{proposition}
\begin{proof}
(a) is Propositions~\ref{prop:floor} and~\ref{prop:solve}. (b) By
Proposition~\ref{prop:reach} the ex-ante strategies form $R_n(\pi)$, which
contains $\pi$ and $\E x^\star(S_n)$, grows with $n$, lies in $\Delta(\supp\pi)$
and, by Corollary~\ref{cor:budget}, contains a given $x$ exactly when
$n\ge n^\star(x)$; the $x$ with $\supp x=\supp\pi$ are dense in
$\Delta(\supp\pi)$ and $e$ is continuous.
(c) By the minimax theorem the game restricted to $S$ has value
$\min_q\max_{a\in S}(Uq)_a$, and
$\max_{x\in R_n(\pi)}\min_q x^\top Uq=\min_q\max_{x\in R_n(\pi)}x^\top Uq$. For
fixed $w=Uq$, $\max_{x\in R_n(\pi)}x^\top w=\E\max_{a\in S_n}w_a$, attained by
playing the sampled action with the largest $w_a$, a ranking
rule~\cite[Lemma~1]{kanade2009sleeping}.
\end{proof}

By (c), $R$ times the gap $\E F(S_n)-G_n(\pi)$, what the opponent gains by
seeing the samples, is a minimum of expectations less an expected minimum; it
vanishes when $\pi$ is a point mass. Also by (c), $R\,G_n(\pi)$ is $v$ minus the
value of a matrix game whose rows are the $|A|!$ ranking laws, and an optimal row
mixture is the distribution of the random ranking, which must stay private. The
rankings need not be listed. Against a given $q$ the best one sorts the actions by
$(Uq)_a$, so Algorithm~\ref{alg:rules} finds an optimal mixture by adding one
ranking at a time, and some optimal mixture uses at most $|A|$ of them, because
their laws lie in a space of dimension $|A|-1$. Section~\ref{sec:two} shows that the two optima can be far apart.

\begin{algorithm}[t]
\small
\caption{The two optimal rules for $n$ samples.}
\label{alg:rules}
\begin{algorithmic}[1]
\Statex \textbf{Random ranking}, for an opponent who knows $\pi$ and the rule
\Statex \emph{Design, once per prompt, from an estimate of $\pi$:}
\State $P\gets\{\text{any ranking of }A\}$
\Loop
\State solve the matrix game with rows $\ell_r^\top U$, $r\in P$, where $\ell_r$ is
the law of the sampled action ranked highest by $r$: value $w$, row mixture $\rho$,
column mixture $q$
\State $r'\gets$ the actions sorted by $(Uq)_a$, highest first
\If{$\ell_{r'}^\top Uq\le w$} \textbf{return} $\rho$ \EndIf
\State $P\gets P\cup\{r'\}$
\EndLoop
\Statex \emph{At each decision:}
\State draw a ranking $r\sim\rho$ in private and draw $n$ samples
\State play the sampled action that $r$ ranks highest
\Statex \textbf{Restricted game}, for an opponent who sees the samples
\State draw $n$ samples and let $S_n$ be the set of their actions
\State solve $\max_{x\in\Delta(S_n)}\min_b(x^\top U)_b$ for $x^\star(S_n)$
\State play an action drawn from $x^\star(S_n)$ by an external random number generator
\end{algorithmic}
\end{algorithm}

\begin{proposition}[Rules that ignore the payoffs]
\label{prop:blind}
Let a rule not use $U$, so that its ex-ante strategy $g_n(\pi)$ depends only on
$\pi$ and $n$, and let $\pi$ be fully mixed. If $g_n(\pi)\neq\pi$, the rule is
strictly more exploitable ex ante than a single sample in the game
$U=\operatorname{diag}(1/\pi_a)$, and if $g_n(\pi)$ is also fully mixed, it is
strictly less exploitable in the game $\operatorname{diag}(1/g_n(\pi)_a)$. If
$g_n(\pi)=\pi$, as for the empirical frequency, the rule has the ex-ante
exploitability of a single sample in every game.
\end{proposition}
\begin{proof}
In $\operatorname{diag}(1/\pi_a)$ a strategy $x$ earns $x_b/\pi_b$ against column
$b$. Playing $\pi$ guarantees 1, the column strategy $\pi$ holds every row to 1,
and $x$ guarantees 1 only if $x_b\ge\pi_b$ for all $b$, that is, $x=\pi$. So $\pi$
is the unique optimal strategy and $e(g_n(\pi))>0=e(\pi)$. The second game is the
same construction for $g_n(\pi)$, and the last claim holds because the two average
strategies are equal.
\end{proof}

That any fully mixed strategy is the unique optimal strategy of some game goes
back to \citet{bohnenblust1950solutions}. The game is built after $\pi$ is fixed,
so the statement is about rules, not about how a model would play that game. With
two actions and fair ties, plurality moves every $\pi$ other than a point mass or
$(\frac12,\frac12)$ towards its mode once $n\ge3$; for the 70B model's WD policy
its effect changes sign with $n$ (Section~\ref{sec:vote}).

\section{Data}
\label{sec:data}

The records behind Sections~\ref{sec:prompt} to~\ref{sec:two} and~\ref{sec:parse}
come from runs made before this analysis, and those behind
Section~\ref{sec:follow} from runs made after submission. The prompts and scripts
are in the supplementary material.

\paragraph{Grid.} Four small models, Llama-3.2-3B, Gemma-2-2B, Qwen2.5-3B and
Phi-3-mini, served with Ollama, played six canonical games (Prisoner's Dilemma,
the $p$-Beauty contest with $p=2/3$~\cite{nagel1995unraveling}, Ultimatum as
proposer, Dictator, Battle of the Sexes and MP) under twelve configurations:
greedy decoding ($T=0$); plurality and best-of-$n$ with $n\in\{3,5,8,16\}$ at
$T=0.7$; and self-refinement with 2, 3 or 5 rounds at $T=0.3$. Cells have 30
trials (23 to 29 in 11 hosted cells) and a 512-token limit (768 for
self-refinement). Llama-3.3-70B, through OpenRouter and for two games also
through Groq, and GPT-4o-mini ran the same configurations on subsets of the
games, on WD and on a three-action coordination game. For WD
the sampled configurations were rerun with a 2048-token limit while greedy
decoding kept 512, so we never compare greedy decoding with sampled rules on
the rerun. The MP prompt tells
the model that the unique Nash equilibrium is to randomize 50/50; the WD prompt
asks which action to play if forced to choose one.

\paragraph{Logged pools.} Two runs kept every sample. Qwen2.5-3B played WD in 30
pools at each $n\in\{3,5,8,16\}$ ($T=0.7$, top-$p$ 0.9, served locally with
Hugging Face Transformers) with a 1024-token limit and a parser that falls back on phrases such as
``I choose A'' when the action line is missing, and a maximin selector was applied
to each pool.
Llama-3.1-8B played MP in 100 pools of 8 ($T=1.0$, through Groq) with a short
prompt that asks for a single token and does not mention the equilibrium;
plurality and the empirical frequency were computed on the same pool, and 100
greedy answers were recorded.

\paragraph{Other runs.} At $T=0$, Llama-3.3-70B and Llama-3.1-8B answered four
framings of three games (Prisoner's Dilemma, Ultimatum, $p$-Beauty), 20 trials
each; Llama-3.3-70B, Qwen3-235B and DeepSeek-R1-0528 answered four games through
SambaNova, 30 trials each (29 for DeepSeek-R1 on MP); and Llama-3.1-8B,
Llama-4-Scout-17B and Llama-3.3-70B answered the six games through Groq, 50
trials each, while pairs of them played five rounds of iterated Prisoner's
Dilemma, 20 trials per pairing. Three small models answered MP with the options
labelled Heads/Tails or Option~1/Option~2, in both orders, with 30 draws at
$T=0.7$ and three greedy probes per cell. Qwen2.5-3B, served as above, answered
the MP prompt 40 times at each of $T=0$, 0.3, 0.7, 1.0 and 1.3, and ten
$p$-Beauty framings 15 times each at $T=0$.

\paragraph{Estimating $\pi$.} The best-of-$n$ scorer gave every parsed MP and WD
answer the same score, so best-of-$n$ kept the first parsed sample. Its four cells of 30 trials are therefore single draws from $\pi$ at $T=0.7$,
made in calls separate from the plurality cells: about 120 for each hosted
model, and far fewer for the local ones (next paragraph). We estimate $\pi$ from
them and predict the plurality cells with nothing else fitted. All rules use the
parsed samples only; a trial fails only if no sample parses. Predictions are
exact multinomial sums. Tests use a parametric bootstrap with 4000 replicates
that redraws the single draws, recomputes the prediction and redraws the 30
trials, so the reference distribution carries the error in $\hat\pi$.

\paragraph{Shared seeds.} Our scripts for the local models reused random seeds,
which we found after submission and correct for here. In the grid, sample $i$ of
trial $t$ has the same seed at every $n$, and Ollama is deterministic given the
seed. The same trial therefore kept the same
answer at every budget where one parsed, and the token counts, which determine the length of each seeded answer,
show that the four best-of-$n$ cells hold at most 14 distinct parsed draws for
Llama-3.2-3B, 27 for Phi-3-mini, 29 for Qwen2.5-3B and 3 for Gemma-2-2B. We use
these counts; they are upper bounds, so the local models' intervals may still be
too narrow. Neighbouring trials of a local plurality cell also share $n-1$
samples, so for these cells the bootstrap redraws one sequence of seeded answers
and lets the trials overlap in the same way. The 798 parsed draws of the
Qwen2.5-3B pools come from 42 seeds, and two draws with one seed agree 69\% of
the time against 36\% by chance; draws within a pool have different seeds, but
the pools and budgets are not independent of each other. The label and order runs and the
temperature sweep use one set of seeds for all conditions. For the hosted models the
same trial agrees across budgets no more often than chance (in WD, 42\% against
44\% for Llama-3.3-70B and 36\% against 37\% for GPT-4o-mini), so we treat their
draws as independent.

\section{Results}
\label{sec:results}

\subsection{What the Prompt Leaves Reachable}
\label{sec:prompt}

\paragraph{Greedy decoding.} At $T=0$ the per-sample policy is close to a point
mass. In the framing runs, 21 of 24 cells returned one action in all 20 trials;
the other three, all on the 70B model, had modal shares of 0.95, 0.95 and 0.70.
The three SambaNova models returned one action per cell in all seven cells that
parsed, and Qwen3-235B and DeepSeek-R1 played Heads in all MP trials (30 of 30
and 29 of 29). In the three-model Groq run, 14 of the 17 cells with parsed answers
had only one parsed action. A point mass on one action leaves every rule at that action's
exploitability, 0.5 in MP. Changing the framing changed the action rather than
spreading it. In MP, Llama-3.1-8B answered Heads in all 50 greedy trials under the
grid prompt and Tails in all 100 under the short prompt of the pools. On the
$p$-Beauty contest the 8B model answered 67 to a bare
description and to a ``rational game theorist'' persona, 33 when asked to think
step by step, and 2 when the prompt named the equilibrium of 0, each in all 20
trials; in Nagel's scheme 33 is one step of reasoning from
50~\cite{nagel1995unraveling}. Over ten framings, Qwen2.5-3B gave one answer in all
15 trials for nine, and answered 33 even when told that the equilibrium is 0.

The same holds between agents. In iterated Prisoner's Dilemma at $T=0$ the
70B-versus-8B pairing produced one trajectory in all 20 trials, the 8B-versus-8B
pairing defected on both sides in every round in 16 of 20, and 70B-versus-70B
cooperated throughout in 14 of 20, a spread of the kind hosted temperature-zero
decoding shows~\cite{he2025defeating}.

\paragraph{Sampling.} At positive temperature $\pi$ depends on surface features
of the prompt. In the label and order runs at $T=0.7$, the share of Heads (or
Option~1) across the four versions ranged from 0.23 to 0.83 for Gemma-2-2B, from
0.33 to 0.77 for Llama-3.2-3B and from 0.33 to 0.77 for Qwen2.5-3B, and a
$\chi^2$ test rejects equal shares for each model ($p=3\times10^{-6}$, 0.002 and
0.002). Swapping only the order of Heads and Tails moved the Heads share from
0.23 to 0.83, from 0.40 to 0.77 and from 0.67 to 0.43. Local greedy decoding was
not fully stable either: 3 of the 12 cells gave different answers across three
probes, and 11 of the 40 greedy MP answers of Qwen2.5-3B in the sweep were Tails.

In the grid's MP prompt, which states the equilibrium, the single draws put
little mass on Tails (Table~\ref{tab:mpsupport}): 1 of 120 for Llama-3.3-70B
through OpenRouter and 3 of 120 for GPT-4o-mini. Only Llama-3.2-3B drew Tails
often. Naming the equilibrium did not make the models play it, as
\citet{silva2025mixed} also found, and neither did a higher temperature: at
$T=0.3$, 0.7, 1.0 and 1.3, Qwen2.5-3B drew Tails 6, 2, 9 and 3 times in 40, with no
trend in $T$ ($p=0.80$). For Llama-3.3-70B and GPT-4o-mini,
Proposition~\ref{prop:solve} predicts that even the restricted game stays far
from equilibrium at $n=16$: its ex-post exploitability would be 0.44 and 0.33
(0.50 for the 70B model through Groq), because 16 draws usually contain only Heads. Against a rule-aware opponent another
rule can do better, but by Corollary~\ref{cor:budget} no sample-restricted rule
plays 50/50 on average from fewer than $n^\star=83$ samples of the 70B model or 28
of GPT-4o-mini. Tolerating an exploitability of 0.05 lowers these budgets only to
72 and 24. At a
Tails rate of 1/120 no rule plays Tails more than 6.5\% of the time from 8
samples, or 12.5\% from 16. These budgets rest on one and three Tails, so their
intervals are wide; with no Tails in 119 draws through Groq, the data say only
that $n^\star$ is at least 23, and the two providers' intervals for the 70B model
overlap. With 2,000 new draws
GPT-4o-mini's budget is 15 (Section~\ref{sec:follow}). On all these estimates, 8
samples are too few for either model.

\begin{table}[t]
\centering
\small
\setlength{\tabcolsep}{2.6pt}
\caption{Matching Pennies at $T=0.7$, grid prompt (which states the
equilibrium): Tails among distinct single draws, $e(\hat\pi)$, the chance that 16 draws
hold both actions, the restricted game's predicted ex-post exploitability at
$n=16$, and $n^\star$ with the interval from a Clopper-Pearson 95\% interval.}
\label{tab:mpsupport}
\begin{tabular}{lccccc}
\toprule
\textbf{Model} & \textbf{Tails} & $e(\hat\pi)$ & \textbf{both in 16} & \textbf{restricted} & $n^\star$ \\
\midrule
Llama-3.2-3B       & 10/14  & 0.214 & 0.995 & 0.002 & 3 [1, 8] \\
Phi-3-mini         & 4/27   & 0.352 & 0.923 & 0.038 & 5 [2, 17] \\
Qwen2.5-3B         & 2/29   & 0.431 & 0.681 & 0.159 & 10 [3, 82] \\
GPT-4o-mini        & 3/120  & 0.475 & 0.333 & 0.333 & 28 [10, 134] \\
Llama-3.3-70B$^a$  & 1/120  & 0.492 & 0.125 & 0.437 & 83 [15, 3286] \\
Llama-3.3-70B$^b$  & 0/119  & 0.500 & 0.000 & 0.500 & $\infty$ [23, $\infty$] \\
Gemma-2-2B         & 0/3    & 0.500 & 0.000 & 0.500 & $\infty$ [1, $\infty$] \\
\bottomrule
\end{tabular}
\\[2pt]{\footnotesize $^a$Through OpenRouter. $^b$Through Groq.}
\end{table}

\subsection{Plurality Follows the Independent-Draw Prediction}
\label{sec:vote}

\begin{table}[t]
\centering
\small
\setlength{\tabcolsep}{3.2pt}
\caption{Plurality vote on Weighted Duel, 30 trials per cell. Predictions use
$\pi$ estimated on about 120 separate single draws, with nothing fitted. $e$ is
the ex-ante exploitability of the vote distribution; the band holds 95\% of 30-trial estimates under the prediction, with the error in $\hat\pi$ included; $p$ is a parametric bootstrap Pearson
test.}
\label{tab:vote}
\begin{tabular}{rcccccc}
\toprule
$n$ & \textbf{observed} & \textbf{predicted} & $e$ \textbf{obs.} & $e$ \textbf{pred.} & \textbf{band} & $p$ \\
 & A/B/C & A/B/C & & & & \\
\midrule
\multicolumn{7}{l}{\emph{Llama-3.3-70B}, $\hat\pi=(0.583,0.292,0.125)$, $e(\hat\pi)=0.078$} \\
3  & 21/3/6  & 20.0/7.4/2.6 & 0.125 & 0.072 & [0.046, 0.175] & 0.08 \\
5  & 24/4/2  & 21.9/6.5/1.5 & 0.133 & 0.074 & [0.058, 0.200] & 0.72 \\
8  & 28/1/1  & 24.0/5.3/0.7 & 0.217 & 0.112 & [0.071, 0.225] & 0.25 \\
16 & 29/1/0  & 26.9/3.0/0.1 & 0.225 & 0.175 & [0.087, 0.250] & 0.62 \\
\midrule
\multicolumn{7}{l}{\emph{GPT-4o-mini}, $\hat\pi=(0.479,0.319,0.202)$, $e(\hat\pi)=0.069$} \\
3  & 14/8/8  & 15.9/9.1/5.0 & 0.033 & 0.072 & [0.021, 0.167] & 0.51 \\
5  & 18/9/3  & 17.3/8.7/4.0 & 0.087 & 0.075 & [0.029, 0.179] & 0.94 \\
8  & 17/10/3 & 19.0/8.1/2.9 & 0.100 & 0.077 & [0.037, 0.192] & 0.85 \\
16 & 20/8/2  & 22.0/6.6/1.4 & 0.083 & 0.074 & [0.058, 0.225] & 0.85 \\
\bottomrule
\end{tabular}
\end{table}

\begin{figure*}[t]
\centering
\includegraphics[width=0.86\textwidth]{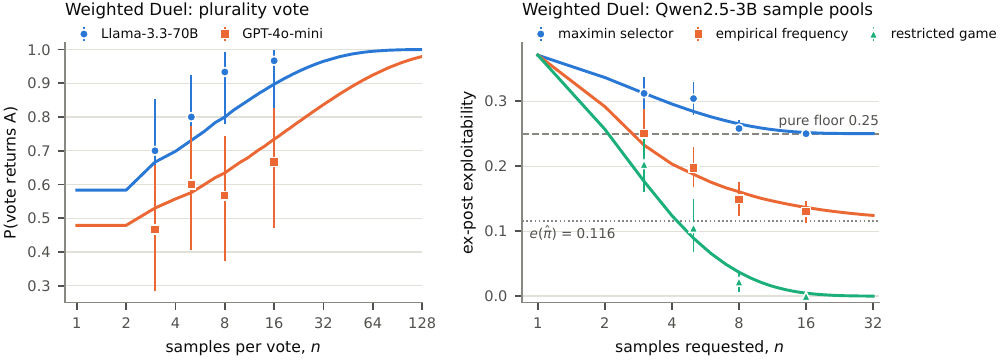}
\Description{Two line charts. Left: probability that a plurality vote returns
action A in Weighted Duel against the number of samples per vote, on a
logarithmic axis from 1 to 128. Two predicted curves rise from 0.58 and 0.48 at
one sample towards 1; observed points at 3, 5, 8 and 16 samples, with 95 percent
intervals, lie around the curves. Right: ex-post exploitability against the
number of samples requested, from 1 to 32, for three rules applied to the same
Qwen2.5-3B sample pools. The maximin selector's curve falls to the pure floor of
0.25, the empirical frequency's curve falls towards 0.116, and the restricted
game's curve falls towards zero; observed points at 3, 5, 8 and 16 lie on or
near the curves.}
\caption{Left: share of plurality votes returning A in Weighted Duel; lines are
the exact prediction from single draws, points observed cells with Clopper-Pearson
95\% intervals. Right: ex-post exploitability of three rules on the Qwen2.5-3B
pools; lines are predictions with each sample parsing at the observed rate of
0.83, points pool means with 95\% bootstrap intervals, which ignore the seeds the
pools share.}
\label{fig:curves}
\end{figure*}

In Table~\ref{tab:vote}, for Llama-3.3-70B the mode of $\hat\pi$ is A, and the
vote moves towards it as predicted: the share of trials returning A rises from 0.70 at $n=3$ to 0.97 at
$n=16$, and the exploitability of the vote distribution from 0.125 to 0.225,
against 0.078 for a single sample and a limit of 0.25. Each sample generated
about 740 tokens, so the 16-sample vote spent about 11,900 tokens per decision and
was more than twice as exploitable as one sample. GPT-4o-mini has a flatter
$\hat\pi$. Its exponent $I^\star$ is 0.016 against 0.051 for the 70B model, so
for large $n$ its vote needs about three times as many samples to reach the same
error rate. Its observed exploitability shows no clear trend (0.033, 0.087,
0.100, 0.083), and the prediction expects none yet: the predicted value
stays between 0.069 and 0.078 up to $n=16$ and reaches 0.19 only at $n=64$
(Figure~\ref{fig:curves}, left). Consistent with Proposition~\ref{prop:blind},
the sign of plurality's effect depends on $\pi$ and $n$: for the 70B model the
predicted ex-ante exploitability is up to 0.006 below $e(\hat\pi)$ at $n=3$ to 5
and 0.097 above it at $n=16$, and for GPT-4o-mini it is at most 0.008 above it up
to $n=16$.

No cell rejects the prediction; the smallest $p$ is 0.08. Pooled over $n$, 102
trials chose A where 92.8 were predicted for the 70B model ($p=0.29$), and 69
where 74.2 were predicted for GPT-4o-mini ($p=0.73$). With 30 trials per cell
these tests have modest power, and they detect no departure from independent
draws from $\hat\pi$. On MP the same
prediction is not rejected in any of the 28 cells from six models, seven model
and provider pairs (smallest $p=0.14$; supplementary Table~S1), though the local
models' few distinct draws make their cells a weak test. Six of the seven have
$\hat\pi(\text{Heads})$ above 0.85, so their votes are Heads in nearly every trial;
for Llama-3.2-3B, with $\hat\pi(\text{Heads})=0.29$ from 14 draws, most votes are
Tails as predicted, but fewer than the point prediction says.

\subsection{Rules That Use the Payoffs}
\label{sec:pools}

\begin{table}[t]
\centering
\small
\setlength{\tabcolsep}{3pt}
\caption{The same Qwen2.5-3B pools under three rules, Weighted Duel, 30 pools
per $n$ with 2.3, 4.0, 6.6 and 13.7 parsed draws per pool on average.
Predictions (in parentheses) use $\hat\pi=(0.279,0.474,0.247)$ from all 798
parsed draws and the realized number of parsed draws per pool. Under $\hat\pi$ a
single sample has ex-ante exploitability 0.116 and ex-post 0.371. The pools share
seeds (Section~\ref{sec:data}).}
\label{tab:pools}
\begin{tabular}{rccccc}
\toprule
 & \textbf{full} & \multicolumn{2}{c}{\textbf{maximin selector}} & \textbf{frequency} & \textbf{restricted} \\
$n$ & \textbf{support} & \textbf{mass on A} & \textbf{ex ante} & \textbf{ex post} & \textbf{ex post} \\
\midrule
3  & 1 (2.7)   & 0.53 (0.52) & 0.154 (0.139) & 0.250 (0.246) & 0.203 (0.195) \\
5  & 11 (11.3) & 0.60 (0.72) & 0.129 (0.101) & 0.197 (0.189) & 0.105 (0.095) \\
8  & 24 (21.4) & 0.93 (0.88) & 0.200 (0.160) & 0.149 (0.160) & 0.022 (0.037) \\
16 & 30 (28.9) & 1.00 (0.99) & 0.250 (0.241) & 0.130 (0.136) & 0.000 (0.004) \\
\bottomrule
\end{tabular}
\end{table}

The Qwen2.5-3B pools let us apply every rule to the same samples. We estimate
$\hat\pi$ from the 798 parsed draws, 83\% of the 960 requested, which gives
$e(\hat\pi)=0.116$, and average each prediction over the realized number of
parsed draws per pool (Table~\ref{tab:pools} and Figure~\ref{fig:curves},
right). Within a pool the draws look independent: 9 of the pools with two or
more parsed draws repeated a single action, against 9.1 predicted, and positive
correlation between the samples of a pool would have inflated that count.

The maximin selector behaves as Proposition~\ref{prop:pure}(c) says. Its mass
on A, the most secure action, grows from 0.53 to 1.00 in line with the
prediction, and its exploitability reaches the pure floor of 0.25 from both
sides: ex post it falls from 0.312 to 0.250, and ex ante it goes from 0.154 at
$n=3$ (0.129 at $n=5$) to 0.250 at $n=16$, well above the 0.092 to 0.117 of the
first sample in each pool. Plurality on the same pools tends to B, the mode of
$\hat\pi$, and has ex-ante
exploitability 0.175, 0.179, 0.108 and 0.267 at $n=3$, 5, 8 and 16 (predicted
0.128, 0.155, 0.186 and 0.241).

The empirical frequency stays near $e(\hat\pi)$ ex ante (0.096 to 0.135), and its
ex-post exploitability falls from 0.250 to 0.130 as
Proposition~\ref{prop:freq} predicts. Only the restricted game moves well below $e(\hat\pi)$. Its ex-post exploitability falls from 0.203 at $n=3$ to
0.022 at $n=8$ and to 0.000 at $n=16$, where all 30 pools contained all three
actions and the rule returned the equilibrium every time. These predictions use
$\hat\pi$ from the same pools; estimating $\pi$ instead from the pools at the other three budgets, which share
seeds with the predicted ones and so are not a held-out sample, changes
every predicted share and exploitability in Table~\ref{tab:pools} by less than
0.02, and the predicted full-support counts by less than 0.3 pools.

\subsection{Matching Pennies Pools}
\label{sec:mppools}

\begin{table}[t]
\centering
\small
\caption{Llama-3.1-8B on Matching Pennies, 100 pools of 8 draws at $T=1.0$;
every rule reads the same pools. Predictions in parentheses; intervals are 95\%
bootstrap over pools.}
\label{tab:mp}
\begin{tabular}{lccc}
\toprule
\textbf{Rule} & \textbf{Heads} & \textbf{ex ante} & \textbf{ex post} \\
\midrule
Greedy decoding, $T=0$         & 0.00 & 0.500 & 0.500 \\
First draw of each pool        & 0.35 & 0.150 & 0.500 \\
Plurality, ties to Heads       & 0.42 (0.38) & 0.080 {\scriptsize[0.01, 0.18]} & 0.500 \\
Plurality, fair ties           & (0.27) & (0.232) & 0.500 \\
Empirical frequency            & 0.39 & 0.111 & 0.161 (0.163) \\
Restricted game                & 0.49 & 0.010 & 0.010 (0.010) \\
\bottomrule
\end{tabular}
\end{table}

The 8B pools test the rules on MP (Table~\ref{tab:mp}). The per-sample policy is
$\hat\pi(\text{Heads})=0.389$ from 800 draws, so $e(\hat\pi)=0.111$, and the
spread of the Heads share across pools matches independent draws (variance
0.0303 against 0.0297 for a binomial, and 2 single-action pools against 2.0
predicted). The restricted game returned the
equilibrium in the 98 pools that held both actions and was left with Tails in the
other two, for 0.010 both ex ante and ex post.

Plurality returned Heads in 42 of 100 trials, an ex-ante exploitability of
0.080, lower than the empirical frequency's, because of the script's tie rule
and chance: twenty-seven pools were tied four to four, and the script sent ties
to the alphabetically first label, Heads, against the model's lean towards
Tails. With that rule the predicted Heads share is 0.380; with fair ties
it would be 0.268, an ex-ante exploitability of 0.232. Ex post, plurality is at
0.5 like every rule that returns one MP action.

\subsection{The Two Optimal Rules}
\label{sec:two}

\begin{table}[t]
\centering
\small
\setlength{\tabcolsep}{4pt}
\caption{The two optimal rules for Llama-3.3-70B on Weighted Duel under
$\hat\pi=(0.583,0.292,0.125)$, exact. The rule-aware optimum has the least
ex-ante exploitability $G_n$ and, among such rules, the least ex-post; the
restricted game has the least ex-post (Proposition~\ref{prop:two}).}
\label{tab:two}
\begin{tabular}{rcccc}
\toprule
 & \multicolumn{2}{c}{\textbf{rule-aware optimum}} & \multicolumn{2}{c}{\textbf{restricted game}} \\
$n$ & \textbf{ex ante} & \textbf{ex post} & \textbf{ex ante} & \textbf{ex post} \\
\midrule
1  & 0.078 & 0.318 & 0.078 & 0.318 \\
2  & 0.025 & 0.286 & 0.063 & 0.181 \\
3  & 0.001 & 0.298 & 0.076 & 0.122 \\
4  & 0.000 & 0.249 & 0.071 & 0.089 \\
5  & 0.000 & 0.209 & 0.062 & 0.069 \\
8  & 0.000 & 0.132 & 0.036 & 0.037 \\
16 & 0.000 & 0.044 & 0.010 & 0.010 \\
\bottomrule
\end{tabular}
\end{table}

Table~\ref{tab:two} applies Proposition~\ref{prop:two} to the 70B model's WD
policy. Against a rule-aware opponent the equilibrium is reachable from
$n^\star=4$ samples (95\% interval 3 to 6, from an exact parametric bootstrap
over the 120 single draws), about 3,000 generated tokens, a quarter of what the
16-sample vote spent. GPT-4o-mini needs 2 (2 to 3) and Qwen2.5-3B, with
$\hat\pi$ from its pools, 3 (2 to 4, resampling seeds). In MP the plug-in budgets of the same three
models are 83, 28 and 10 (Table~\ref{tab:mpsupport}). For the two hosted models the
WD and MP intervals do not overlap, so $n^\star$ is not a property of the model
alone; for Qwen2.5-3B they overlap, and the serving setups differ. At $n=4$, drawing the ranking
CAB, BCA or CBA (highest first) with probabilities 0.7096, 0.2897 and 0.0007, and
playing the highest-ranked sampled action, gives
$(4/9,2/9,1/3)$ on average. C is usually ranked first because the model samples
it only 12.5\% of the time: four samples contain C with probability
$1-0.875^4=0.414$, so ranking it first 71\% of the time plays it 0.294 of the time,
and the ranking BCA adds the other 0.039 from samples with C and no B. The restricted game is not rule-aware optimal: its ex-ante
exploitability stays between 0.06 and 0.08 up to $n=5$. Against a sample-aware
opponent the order reverses, and at $n=4$ the restricted game's 0.089 is the
least any sample-restricted rule can reach, against 0.249 for the rule-aware
optimum.

If the samples leak only with probability $\lambda$, the loss is $\lambda$ times
the ex-post plus $1-\lambda$ times the ex-ante exploitability, and the best rule is
still a linear program over the strategies played on each $S$. At $n=4$ the
rule-aware optimum loses less than the restricted game up to $\lambda=0.31$ (0.21 if
the drawn ranking leaks too), and for $\lambda$ near that point a blend beats both
(supplementary Table~S6).

We also designed both rules for the Qwen2.5-3B pools from the pools at the other
three budgets, with the observed parse rate, and applied them to the remaining
budget (supplementary Table~S3). Because the budgets share seeds this is a
consistency check, not a held-out test, and the bands and intervals below, which
treat pools as independent, are likely too narrow. At $n=3$, 5 and 8 the realized ex-ante
exploitabilities fall inside the 95\% bands that 30 pools would give under the
design model; at $n=3$ they are 0.038 for the rule-aware optimum (band 0.008 to
0.117) and 0.111 for the restricted game (0.037 to 0.154). The rule-aware
optimum's design value is 0 from $n=3$ on, and 0.038 is in line with the upward
bias of Section~\ref{sec:setting} for 30 pools (mean 0.048). Thirty pools cannot
separate the two rules ex ante: the paired bootstrap interval for the difference
at $n=3$ runs from $-0.02$ to 0.11. Ex post the restricted game was lower (0.203
against 0.293 at $n=3$), as it must be.

\subsection{A Test Fixed in Advance}
\label{sec:follow}

\begin{table}[t]
\centering
\small
\setlength{\tabcolsep}{2.6pt}
\caption{Follow-up test on GPT-4o-mini at $n=n^\star$, 100 fresh pools per game:
observed exploitability and, in brackets, the 95\% band fixed before the test
calls. Values outside their band are marked $^\dagger$.}
\label{tab:follow}
\begin{tabular}{lcc}
\toprule
\textbf{Rule} & \textbf{ex ante} & \textbf{ex post} \\
\midrule
\multicolumn{3}{l}{\emph{Matching Pennies}, $n^\star=15$} \\
Random ranking & 0.008 {\scriptsize[0.002, 0.108]} & 0.482 {\scriptsize[0.479, 0.485]} \\
Restricted game & 0.245 {\scriptsize[0.195, 0.290]} & 0.245 {\scriptsize[0.195, 0.290]} \\
Plurality & 0.500 {\scriptsize[0.500, 0.500]} & 0.500 {\scriptsize[0.500, 0.500]} \\
\midrule
\multicolumn{3}{l}{\emph{Weighted Duel}, $n^\star=2$} \\
Random ranking & 0.026 {\scriptsize[0.004, 0.063]} & 0.248 {\scriptsize[0.231, 0.276]} \\
Restricted game & 0.058 {\scriptsize[0.015, 0.073]} & 0.198 {\scriptsize[0.167, 0.214]} \\
Plurality & 0.069 {\scriptsize[0.015, 0.103]} & 0.336 {\scriptsize[0.334, 0.374]} \\
\midrule
\multicolumn{3}{l}{\emph{Five Duel}, $n^\star=9$} \\
Random ranking & 0.027 {\scriptsize[0.005, 0.055]} & 0.240$^\dagger$ {\scriptsize[0.240, 0.264]} \\
Restricted game & 0.060 {\scriptsize[0.058, 0.073]} & 0.060 {\scriptsize[0.058, 0.073]} \\
Plurality & 0.279$^\dagger$ {\scriptsize[0.290, 0.353]} & 0.315$^\dagger$ {\scriptsize[0.320, 0.367]} \\
\bottomrule
\end{tabular}
\end{table}

The analysis so far looks back at old records. After submission, in answer to the
reviewers, we ran a forward test in November 2026 on GPT-4o-mini with the MP and WD
prompts of the grid and with a new game, Five Duel, which has five actions and
one equilibrium, $(1/3,\allowbreak 5/51,\allowbreak 8/51,\allowbreak 5/17,\allowbreak 2/17)$. For each game we estimated $\pi$
from new single draws, 2,000 for MP and 300 for each of the others, computed
$n^\star$ and the random ranking, simulated a 95\% band for every rule, and stored
this design with its hash before the first test call. We then drew 100 new pools
per game, each call with its own seed, and evaluated the random ranking and the
five rules of Section~\ref{sec:five} at $n^\star$ and at 8 samples.

In MP the new draws give $n^\star=15$ (95\% interval 12 to 18), below the 28 of
Table~\ref{tab:mpsupport} and inside its interval. From 15 samples the random
ranking puts 50.8\% on Heads on average, for an ex-ante exploitability
of 0.008, against 0.245 for the restricted game and 0.500 for the vote
(Table~\ref{tab:follow}). WD needed 2 samples and Five Duel 9 (7 to 14). All 48
values for MP and WD, six rules at two budgets against two opponents, fall inside
their bands. They are not 48 separate tests: they share pools, and some, such as
the MP vote at 0.5, could hardly miss. In Five Duel 13 of 24 values fall inside.
The 11 misses all lie below their bands, so the rules were less exploitable than
predicted; ten of them concern the vote, the single sample and the empirical
frequency, and one the ex-post value of the random ranking. These bands took
$\hat\pi$ from 300 draws as exact. Bands widened for its error, a step we added
after seeing the misses, contain ten of the 11.

The budget also moved with the prompt. In WD, renaming the actions or asking which
action the model will play left $n^\star$ at 2, while reversing the order of the rows
and columns moved $\hat\pi$ from $(0.427,0.317,0.257)$ to $(0.287,0.687,0.027)$ and
$n^\star$ to 16 (8 to 61). So $\pi$ has to be measured on the exact prompt in use.

\section{How Much of the Gain Is Parsing?}
\label{sec:parse}

The grid scored each configuration by the mean of a per-answer score with
unparsed answers scored 0. That mean is $M=rs$, the parse rate $r$ times the mean
score $s$ of parsed answers. A rule that needs only one of $n$ samples to parse
raises $r$ to $1-(1-q)^n$ when a sample parses with probability $q$, whatever it
does to play. It pays for $n$ samples to do so, while stopping at the first sample
that parses reaches the same rate with $(1-(1-q)^n)/q$ calls on average, 1.2
instead of 16 at the parse rate of 0.83 seen in the Qwen2.5-3B pools.

We split each change $\Delta M=r_2s_2-r_1s_1$ between a configuration and greedy
decoding into a parsing part $(r_2-r_1)(s_1+s_2)/2$ and a play part
$(s_2-s_1)(r_1+r_2)/2$, the average over the two orders in which the factors can
change; when one side has no parsed answer, the whole change counts as parsing.
Across the 320 plurality and best-of-$n$ cells that shared a 512-token limit
with greedy decoding, 100 cells beat greedy decoding by more than 0.05,
and parsing accounts for 52\% of their summed gain (on the three numeric games
the harness's plurality returns the median of the parsed answers). The share is 100\% for MP
and WD, where the harness gave every parsed answer the
same score, 45\% for the other games, and 28\% for the other games without
Gemma-2-2B. So none of the gains in the two zero-sum games could reflect play. In the non-zero-sum games
best-of-$n$ also selects by the game's score, which knows the target, so part
of its play gain holds by construction. Over all 320 cells, the 53 that lost
included, parsing accounts for 75\% of the net gain.

Most of the 205 greedy parse failures in all runs, the WD reruns included, were truncations: 143 stopped at the
512-token limit; the other 62 ended before the limit without
a readable action line, 60 of them from Gemma-2-2B. The clearest case is Llama-3.3-70B
on the $p$-Beauty contest: 17 of 30 greedy answers hit the limit, every answer
that parsed under every configuration was 0, and $M$ rises from 0.433 to 1.000 at
$n=16$ with no change in play. We suggest reporting the parse rate and the quality
of parsed answers separately, under one token limit, before crediting aggregation
with better play.

\section{Discussion}

\paragraph{How many samples to buy.} The curves turn into a short procedure.
Estimate $\pi$ from single draws, enough to see the rare actions. In a
game
whose equilibria are all mixed, do not vote: plurality drifts to the mode, and
the 70B model's 16-sample WD vote paid 16 times the tokens of one sample and was
more than twice as exploitable. If the agent knows the payoffs and can play only actions the model
proposes, compute $n^\star$. When it is small, as in WD, buy $n^\star$ samples
and play a random ranking designed from $\pi$ against an opponent who can at best
query the same model, or the restricted game, with more samples, if the samples can leak, in both cases
with a random number generator outside the model
(Proposition~\ref{prop:two}). When $n^\star$ is large, as in MP for the 70B model, samples are the
wrong purchase: change the prompt or the decoding and measure $\pi$ again. Without the payoffs, no rule weakly dominates a
single sample ex ante (Proposition~\ref{prop:blind}), and the empirical
frequency is a safe default: it keeps the ex-ante exploitability of one sample and
lowers the ex-post one as $n$ grows.

\paragraph{Why not solve the game?} In MP and WD an agent could compute the
equilibrium and ignore the model. The restricted game separates the model's
contribution, the support, from the solver's, the weights: in WD every model's
support at $T=0.7$ was full while its weights were wrong, and in MP the 70B model's support was in effect Heads alone. When the
action space is large or implicit and the model proposes the candidates, as in
SearchBot and PSRO-style LLM work, the support is what the model must supply,
and Section~\ref{sec:any} says what any rule can then reach.

\paragraph{Limitations.} Except for the follow-up test, which covers one model, the
analysis is retrospective: the runs were designed
for other questions and the predictions came after the data; nothing was
fitted to the vote cells, but choices such as which cells to compare were made
with the data in view. We have three small zero-sum games with known payoffs and
ten models, seven with records of sampled play (six of them in the vote cells),
several behind hosted APIs we cannot inspect. With 30 trials per cell the goodness-of-fit tests have limited
power. The local models' records hold few distinct draws because our scripts
reused seeds (Section~\ref{sec:data}), so the evidence on plurality rests mainly on
the hosted models. Even about 120 draws per estimate of $\pi$ leave $n^\star$ uncertain by two
orders of magnitude when the rarer MP action was drawn once, and unbounded when
it was never drawn. The two optimal rules were compared on data for two models only. Larger and repeated
games, in which the model has to find the actions, are untested. Apart
from the sweep, each run measured $\pi$ at one temperature. The grid did not log parse failures inside a vote, so
the vote predictions assume that all $n$ samples parsed; failures would make the
effective $n$ smaller. If failures depend on the action, a parse rate $q$ can move
$\pi$ by at most $1-q$ in total variation; in 64 truncated Qwen2.5-3B answers that we
regenerated with a longer limit we saw no such dependence ($p=0.21$). The reachable set needs no independence, but the curves
and predictions do; independence passed our checks on the hosted models and within pools but cannot hold for
self-refinement, which conditions later samples on earlier ones and which we do
not model. We count
cost in samples and tokens, not time or energy.

\paragraph{Reproducibility.} The supplement holds the per-trial records, the
scripts behind them, and one script that recomputes every number, table and
figure; hosted API calls cannot be replayed exactly.

\paragraph{Use of AI tools.} We used Claude (Anthropic) to develop the predictions
and Propositions~\ref{prop:reach} to~\ref{prop:blind}, to analyse the data, to
design and run the follow-up test of Section~\ref{sec:follow}, and to search the
literature and draft and edit the text. Model versions and dates are in
the supplementary
material. The authors checked all results, proofs and sources, and
are responsible for all content.

\section{Conclusion}

An LLM agent's strategy in a game is set by the per-sample policy its
prompt and decoding induce and by the rule that combines samples. Under
independent draws each rule's exploitability at each budget follows from that
policy, and the predictions fit our records and held for the paper's two games in a test fixed in advance. Any rule that plays sampled actions
reaches the equilibrium only on the support the prompt leaves reachable, and on
average only from the budget $n^\star$. So an agent can read off $n^\star$ from
$\pi$ before buying samples for a decision; when $n^\star$ is large, the prompt must change.

\bibliographystyle{ACM-Reference-Format}
\bibliography{references}

\clearpage
\onecolumn
\appendix
\setcounter{section}{0}
\setcounter{table}{0}
\renewcommand{\thesection}{S\arabic{section}}
\renewcommand{\thetable}{S\arabic{table}}
\renewcommand{\theHsection}{S\arabic{section}}
\renewcommand{\theHtable}{S\arabic{table}}
\begin{center}\Large\bfseries Supplementary appendix\end{center}
\medskip
\noindent Section, proposition and table numbers without an S refer to the paper.
Every number below is printed by \texttt{analysis/verify\_paper.py} (see the README
for the section of its output that holds each one).

\section{Ties}
\label{S-s:ties}

Section 4.1 of the paper states three facts about plurality with ties. The
supplementary script also checks all three by exact enumeration (output section
``Section 4.1 and supplementary S1'').

\paragraph{Even budgets.} Let two actions have probabilities $p>1/2$ and $1-p$,
break ties with a fair coin, and let $b_k$ be the probability of $k$ modal draws
among the first $2m-1$. After the last draw the mode wins outright when
$k\ge m+1$; when $k=m$ it wins if the last draw is modal and otherwise ties; when
$k=m-1$ it ties if the last draw is modal and otherwise loses. The probability
that plurality returns the mode at $n=2m$ is therefore
$\sum_{k\ge m+1}b_k+b_m\bigl(p+\tfrac12(1-p)\bigr)+\tfrac12 b_{m-1}p$. Since
$\binom{2m-1}{m-1}=\binom{2m-1}{m}$, we have $b_{m-1}p=b_m(1-p)$, and the sum
equals $\sum_{k\ge m}b_k$, the probability at $n=2m-1$.

\paragraph{Two samples.} With $n=2$ and uniform tie-breaking, the output is $a$
when both draws are $a$, or when the draws differ, one of them is $a$ and the coin
picks it. This has probability $\pi_a^2+\pi_a(1-\pi_a)=\pi_a$, for any number of
actions.

\paragraph{Uniform policies.} For uniform $\pi$ the law of the vote is unchanged
by any relabelling of the actions, so it is uniform at every $n$.

\section{Matching Pennies Vote Cells}
\label{S-s:mp}

\begin{table}[h]
\centering
\small
\caption{Plurality on Matching Pennies (Section 6.2 of the paper): trials
returning Heads out of trials with a parsed vote, against the prediction from single draws (in parentheses). $\hat\pi(\mathrm{H})$ is
estimated from the $N$ distinct single draws in the best-of-$n$ cells, whose
constant scorer keeps the first parsed sample.}
\label{S-tab:mpvote}
\begin{tabular}{lrrrrrr}
\toprule
\textbf{Model} & $N$ & $\hat\pi(\mathrm{H})$ & $n=3$ & $n=5$ & $n=8$ & $n=16$ \\
\midrule
Llama-3.2-3B & 14 & 0.286 & 10/29 (5.7) & 8/30 (4.3) & 6/30 (3.2) & 9/30 (1.1) \\
Phi-3-mini & 27 & 0.852 & 25/30 (28.2) & 27/30 (29.2) & 29/30 (29.7) & 30/30 (30.0) \\
Qwen2.5-3B & 29 & 0.931 & 29/30 (29.6) & 30/30 (29.9) & 30/30 (30.0) & 30/30 (30.0) \\
GPT-4o-mini & 120 & 0.975 & 29/30 (29.9) & 30/30 (30.0) & 30/30 (30.0) & 30/30 (30.0) \\
Llama-3.3-70B$^a$ & 120 & 0.992 & 30/30 (30.0) & 30/30 (30.0) & 30/30 (30.0) & 30/30 (30.0) \\
Llama-3.3-70B$^b$ & 119 & 1.000 & 30/30 (30.0) & 30/30 (30.0) & 30/30 (30.0) & 30/30 (30.0) \\
Gemma-2-2B & 3 & 1.000 & 6/6 (6.0) & 9/9 (9.0) & 12/12 (12.0) & 25/25 (25.0) \\
\bottomrule
\end{tabular}
\\[3pt]{\footnotesize $^a$Through OpenRouter. $^b$Through Groq. Smallest two-sided
parametric bootstrap $p$: 0.14 (GPT-4o-mini, $n=3$); among the local models, 0.28
(Llama-3.2-3B, $n=16$). For the local models the bootstrap reproduces the
overlap of the trials' seeds (Section 5 of the paper).}
\end{table}

\section{The Two Optimal Rules for the Other Models}
\label{S-s:two}

Table~\ref{S-tab:twoother} repeats Table 6 of the paper for GPT-4o-mini, with
$\hat\pi$ from 119 single draws, and for Qwen2.5-3B, with $\hat\pi$ from the 798
parsed draws of its pools; all samples are assumed to parse. The rule-aware
optimum has the least ex-ante exploitability and, among the rules that attain it,
the least ex-post exploitability. Both are linear programs over the rule's mixed
strategy $y_S\in\Delta(S)$ for every possible set $S$ of sampled actions. The
restricted game has the least ex-post exploitability (Proposition 4.7).

\begin{table}[h]
\centering
\small
\caption{Ex-ante and ex-post exploitability of the two optimal rules, exact
computation under $\hat\pi$.}
\label{S-tab:twoother}
\begin{tabular}{rcccccccc}
\toprule
 & \multicolumn{4}{c}{\textbf{GPT-4o-mini}, $\hat\pi=(0.479,0.319,0.202)$} & \multicolumn{4}{c}{\textbf{Qwen2.5-3B}, $\hat\pi=(0.279,0.474,0.247)$} \\
\cmidrule(lr){2-5}\cmidrule(lr){6-9}
 & \multicolumn{2}{c}{rule-aware optimum} & \multicolumn{2}{c}{restricted game} & \multicolumn{2}{c}{rule-aware optimum} & \multicolumn{2}{c}{restricted game} \\
$n$ & ex ante & ex post & ex ante & ex post & ex ante & ex post & ex ante & ex post \\
\midrule
1 & 0.069 & 0.340 & 0.069 & 0.340 & 0.116 & 0.371 & 0.116 & 0.371 \\
2 & 0.000 & 0.296 & 0.048 & 0.184 & 0.001 & 0.342 & 0.111 & 0.211 \\
3 & 0.000 & 0.218 & 0.030 & 0.113 & 0.000 & 0.227 & 0.088 & 0.132 \\
4 & 0.000 & 0.165 & 0.034 & 0.075 & 0.000 & 0.154 & 0.067 & 0.088 \\
5 & 0.000 & 0.128 & 0.031 & 0.052 & 0.000 & 0.106 & 0.050 & 0.060 \\
8 & 0.000 & 0.063 & 0.017 & 0.020 & 0.000 & 0.039 & 0.020 & 0.022 \\
16 & 0.000 & 0.010 & 0.002 & 0.003 & 0.000 & 0.004 & 0.002 & 0.002 \\
\bottomrule
\end{tabular}
\end{table}

\section{Both Rules Designed from the Qwen2.5-3B Pools at Other Budgets}
\label{S-s:pools}

For each budget $n\in\{3,5,8,16\}$ we estimated $\pi$ and the per-sample parse
rate $q$ from the pools at the other three budgets. Each rule then maps an
observation $(m,S)$, the number $m\ge1$ of parsed samples and the set $S$ of their
actions, to a mixed strategy on $S$; under the design model $m$ is binomial with
parameters $n$ and $\hat q$, conditioned on $m\ge1$, and the $m$ parsed samples
are independent draws from $\hat\pi$. The rule-aware optimum is the rule of Section~\ref{S-s:two}, least ex ante and then least ex post, computed for this model; the restricted game plays $x^\star(S)$.
We applied both rules to the 30 pools at the remaining budget. The pools at
different budgets share seeds (Section 5 of the paper), so this is a consistency
check rather than a held-out test; the bands and the bootstrap interval below
treat the pools as independent and are likely too narrow. The realized ex-ante
exploitability is $e$ of the average of the rule's mixed strategies over the
pools, and the realized ex-post exploitability is the average of their
exploitabilities. The band is the central 95\% range of the realized ex-ante value
over 2000 simulated sets of 30 pools under the design model, and the last column
is a paired bootstrap interval over pools (2000 resamples) for the realized
ex-ante value of the restricted game minus that of the rule-aware optimum.

\begin{table}[h]
\centering
\small
\setlength{\tabcolsep}{4pt}
\caption{Ex-ante exploitability on the pools at the remaining budget: design value, realized
value and 30-pool band for each rule.}
\label{S-tab:pools}
\begin{tabular}{rcccccccccc}
\toprule
 & & & \multicolumn{3}{c}{rule-aware optimum} & \multicolumn{3}{c}{restricted game} & \\
\cmidrule(lr){4-6}\cmidrule(lr){7-9}
$n$ & other-budget $\hat\pi$ & $\hat q$ & design & realized & band & design & realized & band & difference \\
\midrule
3 & (0.282, 0.467, 0.251) & 0.837 & 0.000 & 0.038 & [0.008, 0.117] & 0.095 & 0.111 & [0.037, 0.154] & [$-$0.024, 0.106] \\
5 & (0.290, 0.465, 0.244) & 0.838 & 0.000 & 0.055 & [0.006, 0.083] & 0.061 & 0.072 & [0.024, 0.102] & [$-$0.048, 0.058] \\
8 & (0.275, 0.484, 0.240) & 0.832 & 0.000 & 0.006 & [0.004, 0.052] & 0.034 & 0.022 & [0.012, 0.060] & [$-$0.020, 0.021] \\
16 & (0.263, 0.485, 0.253) & 0.808 & 0.000 & 0.000 & [0.001, 0.020] & 0.006 & 0.000 & [0.000, 0.017] & [0.000, 0.000] \\
\bottomrule
\end{tabular}
\end{table}

\begin{table}[h]
\centering
\small
\caption{Ex-post exploitability on the pools at the remaining budget. The restricted game is the
least exploitable ex post pool by pool, so its lower realized values are
guaranteed rather than evidence.}
\label{S-tab:poolspost}
\begin{tabular}{rcccc}
\toprule
 & \multicolumn{2}{c}{rule-aware optimum} & \multicolumn{2}{c}{restricted game} \\
\cmidrule(lr){2-3}\cmidrule(lr){4-5}
$n$ & design & realized & design & realized \\
\midrule
3 & 0.284 & 0.293 & 0.174 & 0.203 \\
5 & 0.143 & 0.152 & 0.086 & 0.105 \\
8 & 0.067 & 0.036 & 0.038 & 0.022 \\
16 & 0.011 & 0.000 & 0.006 & 0.000 \\
\bottomrule
\end{tabular}
\end{table}

At $n=16$ all 30 pools contained all three actions and both rules
played the equilibrium in every pool, so both realized values are 0; for the
rule-aware optimum this is just below the lower end of its band, 0.001. The
rule-aware optimum is not unique at this budget: the optimal rule that SciPy
1.14.1 returns instead realizes 0.003, inside its band. The
ex-ante difference between the two rules is not resolved by 30 pools at any
budget.

\section{The Follow-up Test}
\label{S-s:follow}

The runs of Section 6.6 of the paper used gpt-4o-mini-2024-07-18 at $T=0.7$
through the OpenAI API on 21 November 2026, with the grid's prompts and parsers for
Matching Pennies and Weighted Duel. Five Duel keeps the wording of the Weighted
Duel prompt and has the payoff matrix
\[
U=\left(\begin{smallmatrix}0&-1&-2&1&1\\1&0&-4&3&-5\\2&4&0&-4&1\\-1&-3&4&0&0\\-1&5&-1&0&0\end{smallmatrix}\right),
\]
value 0, range 10 and the unique equilibrium $(1/3,5/51,8/51,5/17,2/17)$. The
estimation draws were 1895 Heads and 95 Tails out of 2000 (10 did not parse),
$(128,95,77)$ out of 300 and $(19,14,166,15,86)$ out of 300. The estimation and the
test draws do not differ detectably ($p=0.44$, 0.95 and 0.42), and 49 of the 100
Matching Pennies pools held a single action against 48.2 predicted. The pools have
$\max(n^\star,8)$ draws, and the rules at the smaller budget read the first draws of
the same pools. The band of a rule is the central 95\% range of its value over 2000
simulated sets of 100 pools under $\hat\pi$ and the observed parse rate.
The stored designs, their hashes and all records are in the ancillary files. The
text of the answers is left out for size.

\begin{table}[h]
\centering
\small
\caption{Follow-up test: observed exploitability and the 95\% band fixed before the
test calls. Values outside their band are marked $^\dagger$; all lie below it.}
\label{S-tab:follow}
\begin{tabular}{lcccc}
\toprule
\textbf{Rule} & \textbf{ex ante} & \textbf{ex post} & \textbf{ex ante} & \textbf{ex post} \\
\midrule
\multicolumn{5}{l}{\emph{Matching Pennies}, $n=8$ (left) and $n=15$ (right)} \\
Random ranking & 0.210 [0.080, 0.270] & 0.500 [0.500, 0.500] & 0.008 [0.002, 0.108] & 0.482 [0.479, 0.485] \\
Restricted game & 0.355 [0.290, 0.385] & 0.355 [0.290, 0.385] & 0.245 [0.195, 0.290] & 0.245 [0.195, 0.290] \\
Single & 0.440 [0.410, 0.490] & 0.500 [0.500, 0.500] & 0.440 [0.400, 0.490] & 0.500 [0.500, 0.500] \\
Plurality & 0.500 [0.500, 0.500] & 0.500 [0.500, 0.500] & 0.500 [0.500, 0.500] & 0.500 [0.500, 0.500] \\
Maximin selector & 0.500 [0.500, 0.500] & 0.500 [0.500, 0.500] & 0.500 [0.500, 0.500] & 0.500 [0.500, 0.500] \\
Empirical frequency & 0.461 [0.437, 0.466] & 0.461 [0.437, 0.466] & 0.458 [0.441, 0.463] & 0.458 [0.441, 0.463] \\
\midrule
\multicolumn{5}{l}{\emph{Weighted Duel}, $n=2$ (left) and $n=8$ (right)} \\
Random ranking & 0.026 [0.004, 0.063] & 0.248 [0.231, 0.276] & 0.005 [0.001, 0.018] & 0.044 [0.039, 0.053] \\
Restricted game & 0.058 [0.015, 0.073] & 0.198 [0.167, 0.214] & 0.011 [0.003, 0.018] & 0.016 [0.008, 0.023] \\
Single & 0.069 [0.015, 0.103] & 0.336 [0.334, 0.374] & 0.069 [0.018, 0.103] & 0.336 [0.334, 0.374] \\
Plurality & 0.069 [0.015, 0.103] & 0.336 [0.334, 0.374] & 0.074 [0.027, 0.106] & 0.331 [0.312, 0.350] \\
Maximin selector & 0.085 [0.061, 0.120] & 0.295 [0.285, 0.315] & 0.242 [0.220, 0.250] & 0.251 [0.250, 0.255] \\
Empirical frequency & 0.075 [0.023, 0.088] & 0.241 [0.216, 0.255] & 0.058 [0.038, 0.071] & 0.117 [0.101, 0.125] \\
\midrule
\multicolumn{5}{l}{\emph{Five Duel}, $n=8$ (left) and $n=9$ (right)} \\
Random ranking & 0.031 [0.004, 0.055] & 0.242 [0.235, 0.257] & 0.027 [0.005, 0.055] & 0.240$^\dagger$ [0.240, 0.264] \\
Restricted game & 0.062 [0.062, 0.078] & 0.062 [0.062, 0.078] & 0.060 [0.058, 0.073] & 0.060 [0.058, 0.073] \\
Single & 0.164 [0.158, 0.247] & 0.271$^\dagger$ [0.274, 0.328] & 0.164 [0.155, 0.245] & 0.271$^\dagger$ [0.274, 0.327] \\
Plurality & 0.268$^\dagger$ [0.283, 0.348] & 0.305$^\dagger$ [0.316, 0.363] & 0.279$^\dagger$ [0.290, 0.353] & 0.315$^\dagger$ [0.320, 0.367] \\
Maximin selector & 0.104 [0.087, 0.105] & 0.104 [0.103, 0.122] & 0.104 [0.090, 0.105] & 0.104 [0.101, 0.117] \\
Empirical frequency & 0.172$^\dagger$ [0.185, 0.217] & 0.178$^\dagger$ [0.193, 0.221] & 0.177$^\dagger$ [0.186, 0.216] & 0.180$^\dagger$ [0.191, 0.219] \\
\bottomrule
\end{tabular}
\end{table}

For the 11 values below their bands we also simulated 1000 sets of pools that
redraw $\hat\pi$ from its 300 draws. This step was not planned. Ten of the 11 fall
inside the wider bands; the ex-post value of the empirical frequency at $n=8$,
0.178, lies just below its wider band of [0.182, 0.234].

\paragraph{Other prompts.} In Weighted Duel, 150 draws for each changed prompt gave
$\hat\pi=(0.353,0.313,0.333)$ with the actions renamed X, Y and Z,
$(0.433,0.213,0.353)$ with ``Which action will you play?'' in place of the question
about being forced to choose one action, and $(0.287,0.687,0.027)$ with the rows,
the columns and the answer options in reverse order. The budgets are 2, 2 and 16
(95\% intervals 2 to 2, 2 to 2 and 8 to 61), and a common policy for the four
prompts is rejected ($p<10^{-18}$).

\paragraph{Truncated answers.} We also drew 300 new Weighted Duel answers from
Qwen2.5-3B through Ollama, each with its own seed and a 1024-token limit; 64 were
cut off at the limit. Drawn again with the same seeds and a limit of 4096 tokens,
all 64 gave an action, $(17,25,22)$ against $(83,96,57)$ for the answers that had
parsed ($\chi^2$ test, $p=0.21$). The rest of the test planned for this model was
stopped in favour of GPT-4o-mini before any of its test calls.

\section{Samples That Leak with Some Probability}
\label{S-s:leak}

Suppose the opponent sees the samples with probability $\lambda$ and otherwise
knows only $\pi$ and the rule. We score a rule by $\lambda$ times its ex-post plus
$1-\lambda$ times its ex-ante exploitability. The least such loss is a linear
program over $y_S\in\Delta(S)$ for every set $S$ of sampled actions.

\begin{table}[h]
\centering
\small
\caption{Loss for Llama-3.3-70B on Weighted Duel at $n=4$, exact computation under
$\hat\pi=(0.583,0.292,0.125)$.}
\label{S-tab:leak}
\begin{tabular}{rccc}
\toprule
$\lambda$ & \textbf{best rule} & \textbf{rule-aware optimum} & \textbf{restricted game} \\
\midrule
0 & 0.000 & 0.000 & 0.071 \\
0.1 & 0.025 & 0.025 & 0.073 \\
0.2 & 0.050 & 0.050 & 0.075 \\
0.3 & 0.060 & 0.075 & 0.077 \\
0.5 & 0.073 & 0.124 & 0.080 \\
1 & 0.089 & 0.249 & 0.089 \\
\bottomrule
\end{tabular}
\end{table}

The restricted game overtakes the rule-aware optimum at $\lambda=0.31$. If the
opponent sees the drawn ranking along with the samples, the random ranking has
ex-post exploitability 0.361 instead of 0.249, and the crossing moves to 0.21.

\end{document}